\documentclass[sigconf,10pt]{acmart}
\setcopyright{none}

\usepackage{amsmath}

\usepackage[linesnumbered,ruled,vlined]{algorithm2e}
\usepackage{subcaption}
\begin{document}

\title{EdgeVisor: Breaking the Optimization Deadlock in Collaborative LLM Inference across Mobile Devices}

\author{Yanhui Bian}
\affiliation{%
  \institution{University of Electronic Science and Technology of China}
  \city{Chengdu}
  \country{China}
}
\email{yhbian@std.uestc.edu.cn}

\author{Weihong Wu}
\affiliation{%
  \institution{University of Electronic Science and Technology of China}
  \city{Chengdu}
  \country{China}
}
\email{wuweihong@uestc.edu.cn}

\author{Can Chen}
\affiliation{%
  \institution{University of Electronic Science and Technology of China}
  \city{Chengdu}
  \country{China}
}
\email{wsong0042@gmail.com}

\author{Jiayi He}
\affiliation{%
  \institution{University of Electronic Science and Technology of China}
  \city{Chengdu}
  \country{China}
}
\email{jiayihefox@foxmail.com}

\author{Caiqi Zhou}
\affiliation{%
  \institution{University of Electronic Science and Technology of China}
  \city{Chengdu}
  \country{China}
}
\email{2023010905011@std.uestc.edu.cn}

\author{Zonghang Li}
\affiliation{%
  \institution{Mohamed bin Zayed University of Artificial Intelligence (MBZUAI)}
  \city{Abu Dhabi}
  \country{United Arab Emirates}
}
\email{zonghang.li@mbzuai.ac.ae}

\author{Yingsheng Geng}
\affiliation{%
  \institution{Beijing University of Posts and Telecommunications}
  \city{Beijing}
  \country{China}
}
\email{gys@bupt.edu.cn}

\author{Hongfang Yu}
\affiliation{%
  \institution{University of Electronic Science and Technology of China}
  \city{Chengdu}
  \country{China}
}
\email{yuhf@uestc.edu.cn}

\author{Hongke Zhang}
\affiliation{%
  \institution{Beijing Jiaotong University}
  \city{Beijing}
  \country{China}
}
\email{hkzhang@bjtu.edu.cn}


\begin{abstract}
Deploying Large Language Models (LLMs) in edge-native environments is fundamentally bottlenecked by dual Zero-Prior dynamics: transient hardware capabilities and stochastic wireless connectivity. Consequently, existing distributed inference systems are trapped in an Optimization Deadlock: rigid static partitioning inevitably yields computational stragglers, while naive dynamic offloading triggers prohibitive migration storms due to the gigabyte-scale, state-heavy KV-Cache. To break this deadlock, we architect EdgeVisor, a high-performance distributed inference runtime built upon a capability-centric virtualization kernel. EdgeVisor introduces the Virtual Group (VG) abstraction to function as an architectural shock absorber, decoupling the logical execution pipeline from underlying physical volatility. Internally, a three-granularity Just-In-Time (JIT) orchestrator dynamically recompiles execution plans across Task, Token, and Layer levels. Crucially, EdgeVisor pairs this global planner with an indirection-based execution fabric and a Shadow KV-Cache manager, transforming destructive topology reconstruction into lightweight, zero-downtime pointer swizzling. Experiments on a heterogeneous mobile cluster demonstrate that EdgeVisor improves overall inference throughput by 1.65$\times$ and reduces tail latency by 46\% to 60\% compared to state-of-the-art baselines, paving the way for robust, privacy-preserving AI capabilities on unpredictable edge infrastructures.
\end{abstract}



\maketitle


\section{Introduction}
\label{sec: introduction}

Deploying Large Language Models (LLMs) on diverse mobile devices ensures data sovereignty and low latency for real-time tasks ~\cite{friha2024llm, jiang2026edge, zheng2025review}. However, since single-device execution is fundamentally constrained by the mobile memory wall ~\cite{perumal2025optimizing, li2025prima}, collaborative LLM inference has emerged as a practical paradigm to pool fragmented resources and synthesize a distributed engine ~\cite{luo2025toward, yang2024efficient, wu2026new}. 

However, the synchronous nature of LLMs mismatches the volatility of edge environments. When ported to the edge, cloud-native distributed runtimes face a paradigm we formalize as \textbf{Zero-Prior Inference}. We explicitly define this setting as the unpredictable nature of physical environments during the actual inference execution phase. While permitting a one-time, lightweight capability profiling during initialization, the system strictly operates without relying on a priori fluctuation probability models or predictive oracles once inference commences ~\cite{wang2025deploying, li2023joint}. Unprofiled temporal fluctuations, such as thermal throttling or wireless occlusion, instantly paralyze the synchronous pipeline~\cite{kakolyris2025throttll, wang2025lm, benoit2020impact}.

Operating under this assumption traps conventional runtimes in an \textbf{Optimization Deadlock}: attempting to optimize inference speed by offloading LLM layers from a slow node becomes deadlocked because transferring the associated intermediate states over wireless links takes longer than the compute time saved ~\cite{zheng2025review}. This deadlock is driven by two underlying hurdles:
\begin{enumerate}
    \item \textbf{Spatial Unknown.} Without real-time hardware profiling, the system cannot predict which device will degrade into a straggler, resulting in unpredictable task assignments ~\cite{li2023adaptive};
    \item \textbf{Temporal Unknown.} Because logical tasks are tightly coupled to physical nodes, reallocation requires migrating gigabytes of KV-Cache ~\cite{kwon2023efficient}. Due to this prohibitive cost model, the optimization process aborts the migration, leaving the pipeline stranded.
\end{enumerate}


To break this deadlock, we present EdgeVisor, a collaborative LLM inference framework driven by a capability-centric virtualization architecture that decouples logical execution from physical device binding~\cite{mansouri2021review, saini2024edge, tao2019survey}. To address the spatial unknown, EdgeVisor introduces a Virtual Group (VG) abstraction acting as an \textit{architectural shock absorber}. By actively absorbing dynamic hardware variances internally, the VG masks physical heterogeneity and presents a stable logical boundary to the pipeline. To address the temporal unknown, EdgeVisor employs a 3-level Just-In-Time (JIT) orchestration kernel combined with a zero-downtime pointer swizzling mechanism. The JIT kernel dynamically recompiles execution plans at runtime, while pointer swizzling bypasses the prohibitive KV-Cache transfer, eliminating the network latency penalty and enabling optimizations that would otherwise stall.

Specifically, we make the following contributions: 
\begin{enumerate}
    \item \textbf{EdgeVisor Architecture and Virtualization Plane.} Detailed in Section~\ref{sec: system design}, we design a capability-centric architecture that introduces the Virtual Group (VG) abstraction to encapsulate physical capabilities. This effectively masks spatial heterogeneity and hardware blindness from the logical runtime.
    
    \item \textbf{The JIT Orchestration Kernel.} Presented in Section~\ref{sec: algorithm}, we solve the dynamic scheduling challenge via a three-granularity (Task-Token-Layer) planner. It continuously recompiles execution plans to adapt to temporal fluctuations with strictly bounded polynomial complexity.
    
    \item \textbf{The Stateful Runtime Fabric.} As implemented in Section~\ref{sec: implementation}, we introduce a zero-recomputation Shadow KV-Cache manager and pointer swizzling tables. This fabric enables zero-downtime topology mutation, converting prohibitive network state migrations into deterministic $\mathcal{O}(1)$ memory pointer updates.
    
    \item \textbf{System Evaluation.} Evaluated in Section~\ref{sec: experiments}, we deploy the EdgeVisor prototype on a heterogeneous mobile cluster. Empirical results demonstrate that our system successfully breaks the Optimization Deadlock and outperforms state-of-the-art baselines under Zero-Prior conditions.
\end{enumerate}

\section{Background and Motivation}
\label{sec: background}

Because commodity mobile operating systems and background processes typically occupy 3-4 GB of RAM, executing even an INT4-quantized 14B model ($\approx$ 9.5 GB) pushes devices to the absolute brink of Out-of-Memory (OOM) crashes ~\cite{zheng2026joint, wang2024mnn, liang2026reliable, alizadeh2024llm}. Furthermore, hosting larger state-of-the-art models (e.g., 70B) is fundamentally impossible on a single node. This prohibitive memory wall renders single-device execution fundamentally infeasible, strictly necessitating the distributed deployment and orchestration of LLMs across multiple edge nodes ~\cite{alizadeh2024llm}.

\subsection{Dual Zero-Prior Dynamics}
State-of-the-art distributed frameworks (e.g., Megatron-LM, vLLM) rely on provisioned guarantees like homogeneous GPUs and stable interconnects. The edge-native environment breaks these assumptions, governed by dual Zero-Prior dynamics ~\cite{sardellitti2015joint, benoit2020impact, jeonphoenix}. 

\textbf{Hardware Volatility (Transient Compute).} Sustained matrix multiplications cause rapid heat buildup in mobile chipsets. The resulting thermal throttling and OS resource preemption degrade a device's FLOPS in seconds, rendering static offline profiling obsolete immediately after execution begins~\cite{lee2018thermal, tan2024thermal}. 

\textbf{Connectivity Volatility (Stochastic Bottlenecks).} Wireless links function as highly unreliable transport layers. User mobility and physical obstacles cause sharp, unpredictable bandwidth jitters, creating a fluid network topology that defies static assumptions \cite{ko2018wireless}.

\subsection{Empirical Motivation}
\label{subsec: empirical_motivation}
To quantitatively illustrate the impact of Zero-Prior dynamics, we measure the inference latency (ms/tok) of a distributed Llama-3.1-8B model under varying physical edge conditions (Table ~\ref{tab:optimization_deadlock_data}). 

\begin{table}[t]
\centering
\caption{Distributed Inference Latency (ms/tok) under varying physical volatility. \textbf{Baselines:} Single Device: 402.7; Ideal Distributed: 325.3.}
\label{tab:optimization_deadlock_data}
\scriptsize
\setlength{\tabcolsep}{3pt}
\begin{tabular}{@{}cc | cc | cc@{}}
\toprule
\multicolumn{2}{c|}{\textbf{Exp 1: Net Bottleneck}} & \multicolumn{2}{c|}{\textbf{Exp 2: Straggler}} & \multicolumn{2}{c}{\textbf{Exp 3: Net Jitter}} \\
Bandwidth & Latency & Compute & Latency & Drop Rate & Latency \\
\midrule
20 Mbps & 376  & 67.5\% & 559  & 1\%  & 356 \\
15 Mbps & 443  & 50.0\% & 870  & 2\%  & 399 \\
10 Mbps & 584  & 37.5\% & 1342 & 5\%  & 1033 \\
7 Mbps  & 780  & 25.0\% & 1950 & 10\% & 4664 \\
5 Mbps  & 1089 & 12.5\% & 3909 & 20\% & 63k* \\
\bottomrule
\multicolumn{6}{l}{\tiny{*Note: 20\% packet loss induces substantial TCP retransmissions ($\approx$ 63.1s).}}
\end{tabular}
\end{table}

\textbf{The Baseline.} Single-device execution yields a latency of 402.7 ms/tok. An ideal distributed execution (stable 30 Mbps, zero packet loss) reduces this to 325.3 ms/tok, confirming collaborative inference fundamentally accelerates execution. However, this advantage collapses under physical volatility. 

\textbf{Connectivity Volatility (Exp 1 \& 3).} Optimizing for computation exposes the system to network bottlenecks. Exp 1 shows distributed latency monotonically increases as bandwidth decreases. More critically, Exp 3 reveals that because traditional inference relies on TCP to transmit substantial KV-Cache states, high packet loss induces substantial TCP retransmissions. This drives communication latency to an impractical 63k ms at 20\% loss.

\textbf{Hardware Volatility (Exp 2).} Conversely, rigidly routing data to avoid bad links forces computation onto thermally throttled devices. As the offloaded node's compute drops to 12.5\%, overall latency degrades severely to 3909 ms/tok due to the classic straggler effect.

This empirical evidence rigorously confirms that static, device-centric partitioning fundamentally fails to balance computation and communication under volatile conditions.

\subsection{The Fragility of Device-Centric Adaptation}
\begin{figure}[t]
  \centering
  \includegraphics[width=0.9\columnwidth]{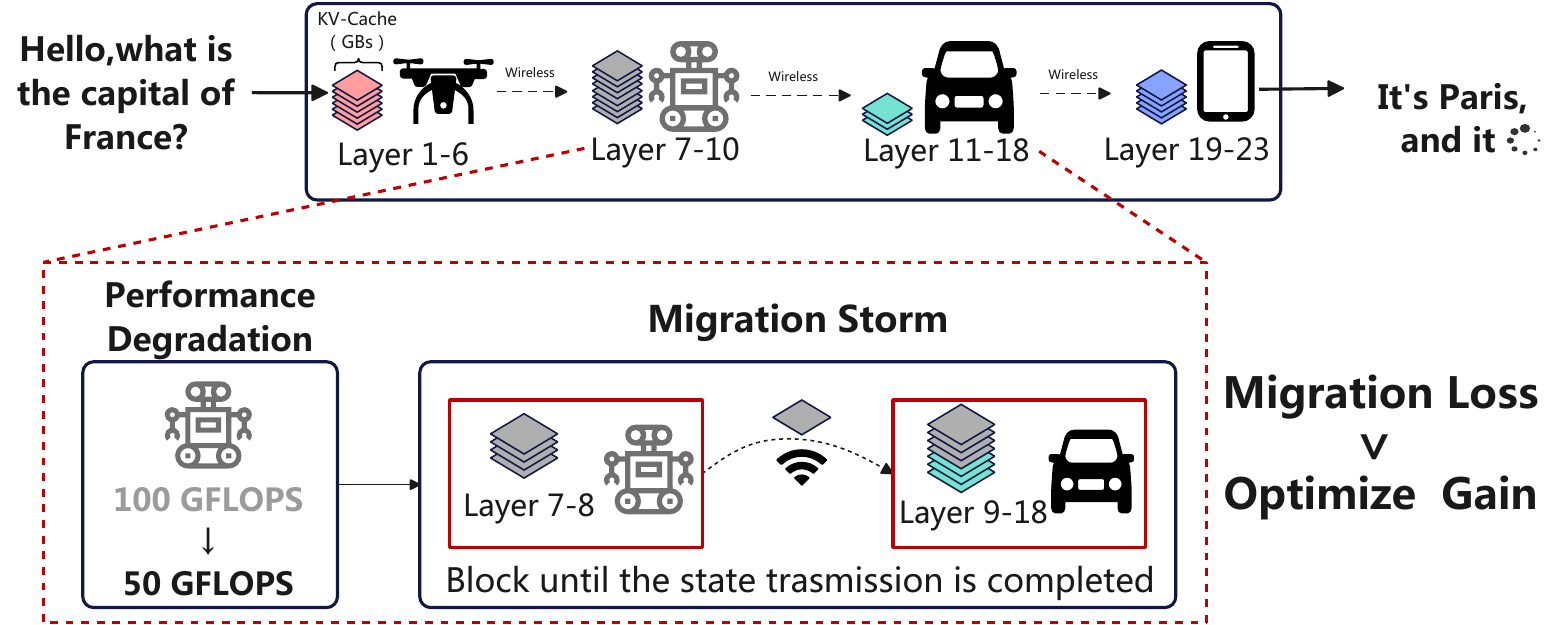}
  \caption{Illustration of the Optimization Deadlock in edge-native LLM inference. Rigid static partitioning inevitably yields computational stragglers, while dynamic task offloading triggers severe KV-Cache migration storms across wireless links.}
  \label{fig:intro}
  \vspace{-3mm}
\end{figure}

Faced with the conflicting demands revealed by our empirical measurements, existing strategies inevitably collapse into a catastrophic state of Optimization Deadlock (Figure ~\ref{fig:intro}). The root cause is architectural: current systems enforce a tight physical coupling where logical tasks are rigidly bound to specific IP addresses. In this fragile architecture, any tactical maneuver to optimize one dimension inevitably inflicts a severe penalty on the other.

\textbf{Risk A: Network Congestion.} Redistributing workloads to bypass a thermally throttled device strictly routes data over suboptimal wireless links. The latency gained from faster computation is instantly negated by severe transmission lag.

\textbf{Risk B: Computational Stragglers.} Conversely, optimizing data paths to avoid wireless jitter forces the system to dump workloads onto suboptimal edge nodes, creating severe computational bottlenecks and straggler effects.

While dynamic offloading mechanisms attempt to escape these risks through runtime task reallocation, they suffer from a fundamental architectural limitation in the LLM context: the incapability of lightweight state management. Autoregressive LLMs are based on a gigabyte-scale KV-Cache. Consequently, any local physical fluctuation triggers a global migration storm. To adapt to transient wireless jitter, the framework must destructively tear down the logical pipeline and re-transmit massive KV-Cache data \cite{borzunov2023petals, kwon2023efficient}. Because migrating this substantial state over constrained links takes significantly longer than the inference task itself, the network penalty of dynamic adaptation completely eclipses its execution benefits, necessitating the capability-centric virtualization paradigm proposed in EdgeVisor.

\section{EdgeVisor Architecture and Virtualization Plane}
\label{sec: system design}

To resolve the Optimization Deadlock identified in Section ~\ref{sec: introduction} and Section ~\ref{sec: background}, EdgeVisor moves beyond simple task offloading to construct a full-stack distributed inference runtime. Unlike traditional approaches that treat devices as static compute nodes, EdgeVisor implements a capability-centric virtualization kernel. This kernel decouples the logical execution flow (logical space) from the volatile physical infrastructure (physical space). This architectural decoupling allows the system to maximize inference throughput via stable virtual capabilities, while autonomously handling hardware and connectivity volatility via driver-level adaptation.

\subsection{System Overview}
\label{subsec: architecture overview}

\begin{figure}[t]
  \centering
  \includegraphics[width=0.95\columnwidth]{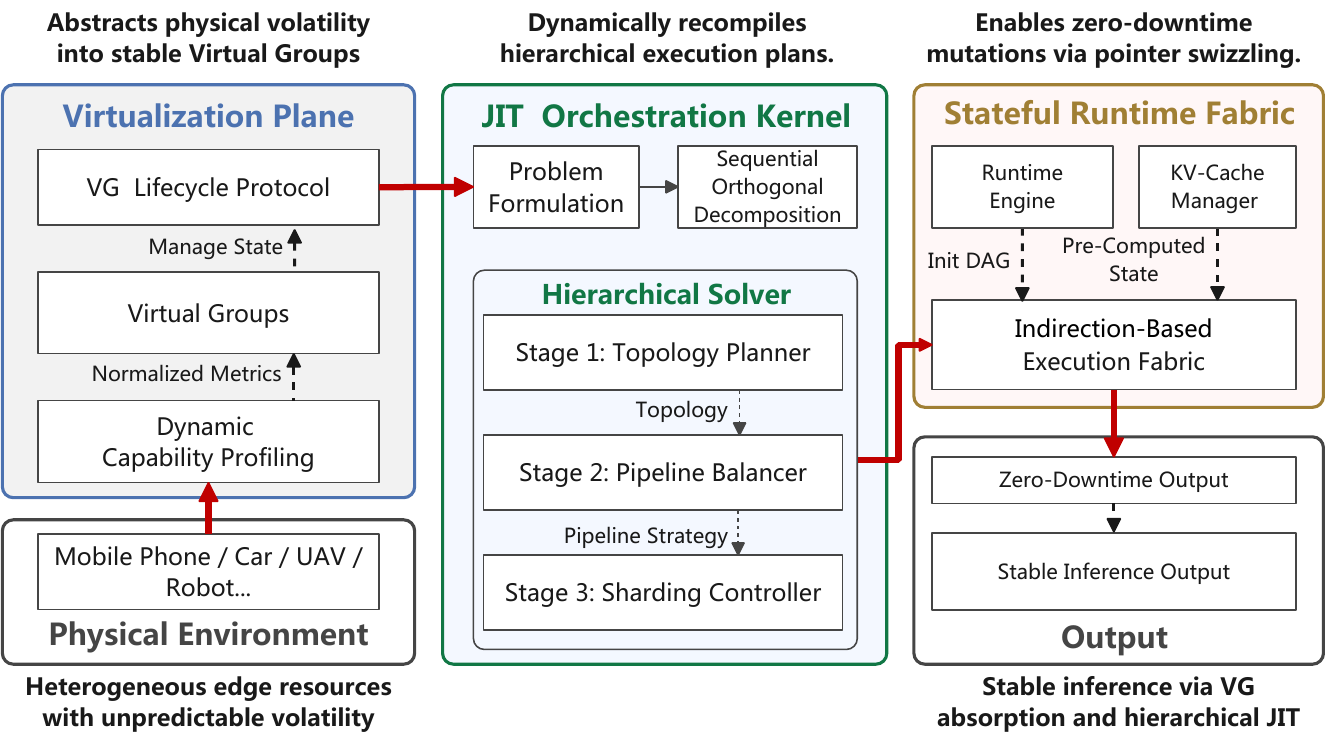}
  \caption{The overall system architecture of EdgeVisor. It comprises three vertically integrated subsystems: the Virtualization Plane for volatility abstraction, the JIT Orchestration Kernel for hierarchical scheduling, and the Stateful Runtime Fabric for state management.}
  \label{fig:architecture}
  \vspace{-5mm}
\end{figure}

As illustrated in Fig. ~\ref{fig:architecture}, EdgeVisor is architected as a vertically integrated virtualization stack comprising three active subsystems:

The virtualization plane acts as the hardware abstraction layer (HAL). This subsystem ingests raw telemetry from the physical cluster $\mathcal{G}_{phy}$ and executes a graph contraction protocol to fuse volatile physical devices into stable, high-bandwidth VGs. This layer serves as the system's shock absorber, filtering out high-frequency jitter (e.g., transient packet loss) before it propagates to the global scheduler.

\begin{figure}[t]
  \centering
  \includegraphics[width=0.95\columnwidth]{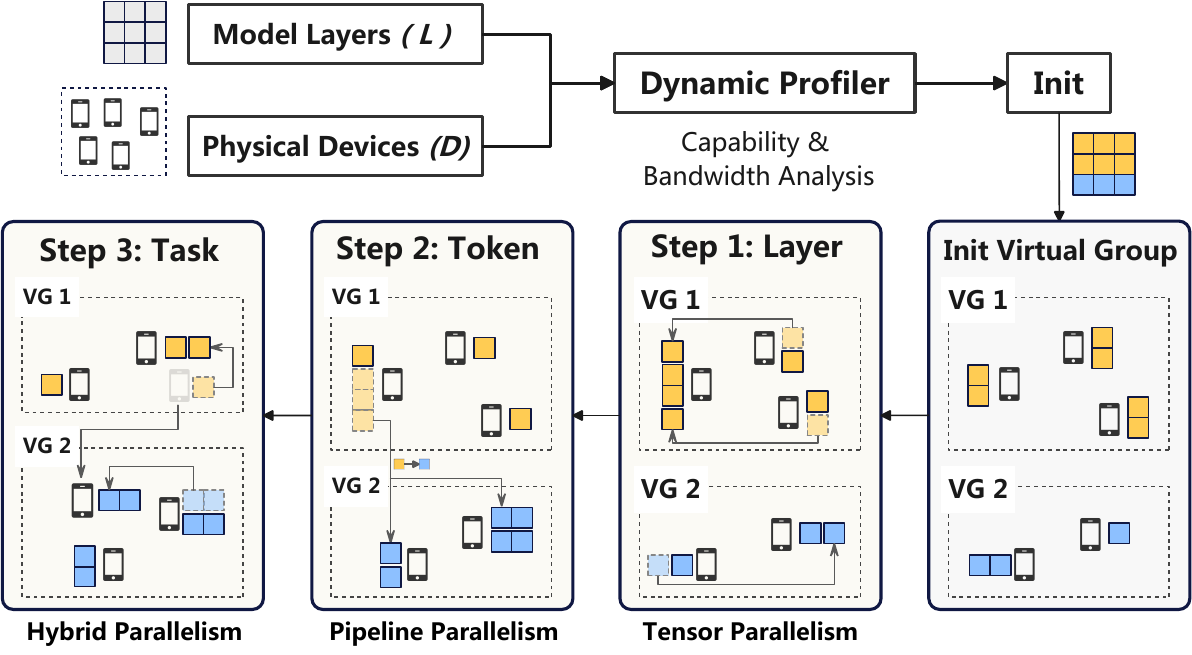}
  \caption{The hierarchical execution workflow. After aggregating physical devices into Virtual Groups (VGs) via dynamic profiling, the JIT Orchestration Kernel maps model layers using a three-granularity (Task, Token, Layer) decomposition strategy.}
  \label{fig:workflow}
  \vspace{-2mm}
\end{figure}
    
The JIT orchestration kernel serves as the system's global decision engine. This layer runs the three-granularity scheduler (as illustrated in Figure \ref{fig:workflow} detailed in Section ~\ref{sec: algorithm}). Instead of solving a monolithic NP-Hard routing problem across all devices, the kernel treats the VGs as standardized compute units. It dispatches logical pipeline stages ($\Psi$) and balances token-level loads ($\mathbf{N}$) with millisecond-level latency.
    
The stateful runtime fabric functions as the distributed context backbone to manage the lifecycle of the substantial LLM state. To prevent catastrophic migration storms, the runtime implements a differential state engine. It continuously monitors the stability condition (Eq. ~\ref{eq:stability_condition}) and, upon violation, triggers precise, zero-copy pointer updates to evolve the topology without tearing down the active KV-Cache pipeline.

\subsection{The Virtualization Plane: Virtual Groups}
\label{subsec: vg_abstraction}

At the core of EdgeVisor's architecture is the necessity to bridge the gap between fragile LLM pipelines and volatile physical devices. To achieve this, we introduce the VG abstraction. The VG is not merely a mathematical set of nodes; rather, it serves as the fundamental runtime container of EdgeVisor. Similar to how a Docker container encapsulates OS dependencies to provide a uniform software environment, a VG encapsulates hardware heterogeneity and intra-op parallelism to provide a predictable, standardized compute unit.

\subsubsection{System-Level Encapsulation}

EdgeVisor enforces a fundamental isolation boundary at the VG level through both internal and external mechanisms.

Internally (the physical loop), devices within a VG form a tightly coupled Tensor Parallel (TP) domain. The VG autonomously manages complex intra-group communication and thermal-aware load rebalancing ($\boldsymbol{\alpha}$). 

Externally (the logical loop), the VG exposes a unified virtual device interface to the global pipeline. The global scheduler sees a VG as a single, predictable computing unit, remaining oblivious to whether it contains one flagship smartphone or three mid-range tablets.

\subsubsection{The Shock Absorber Mechanism}

In an edge environment, physical nodes constantly experience micro-jitters, such as transient thermal throttling or brief link interference. If every minor jitter triggered a global pipeline reconfiguration, the system would collapse under orchestration overhead. To prevent this, the VG functions as an architectural shock absorber that establishes a robust failure propagation boundary. Let $\Delta(t)$ denote the volatility of physical resources. The VG acts as a low-pass filter, neutralizing local perturbations internally without disrupting the global pipeline, provided that the stability condition remains satisfied:

\begin{equation}
\label{eq:stability_condition}
\forall t, \quad V_{cap}^{(k)}(t) - \Delta(t) \ge V_{req}^{(k)} \implies \text{Action} = \text{Local\_Rebalance}(\boldsymbol{\alpha})
\end{equation}

Under this condition, the VG triggers an internal micro-rebalancing (adjusting intra-group split ratios $\boldsymbol{\alpha}$) within milliseconds. The perturbation is fundamentally encapsulated. Only when Eq. (~\ref{eq:stability_condition}) is violated does the failure propagate upward to the orchestration kernel.

\subsubsection{Formal Definition}
We formally define the VG through rigorous graph operators. The construction operator $\Psi$ is a graph contraction mapping the physical graph $\mathcal{G}_{phy}$ to a logical chain:
    \begin{equation}
    \Psi: \mathcal{G}_{phy} \to \{VG_1, \dots, VG_K\} \quad \text{s.t.} \quad VG_i \cap VG_j = \emptyset, \; \forall i \neq j
    \end{equation}
    
The mutation operator $\mathcal{M}$ handles scale-out or degradation via dynamic set operations without breaking the logical topology:
    \begin{equation}
    VG_k' = \begin{cases} 
    VG_k \cup \{d_{new}\} & \text{if Scale-out} \\
    VG_k \setminus \{d_{fail}\} & \text{if Degradation}
    \end{cases}
    \end{equation}

To interface with the orchestration kernel, each VG exposes a standardized capability interface:
\begin{equation}
\label{eq:vg_interface}
\text{Interface}(VG_k) \to V_{cap}^{(k)} = \{ C_{comp}^{(k)}, C_{mem}^{(k)}, C_{bw}^{(k)} \}
\end{equation}

\subsection{Dynamic Capability Profiling}
\label{subsec: capability_profiling}

To expose the standardized interface defined in Eq. (~\ref{eq:vg_interface}) despite underlying heterogeneity, the \textbf{Resource Virtualizer} implements a \textit{Dynamic Capability Profiling} mechanism.

\subsubsection{Heterogeneity Normalization}
Directly comparing raw metrics across different chipsets is infeasible due to architectural disparities. To bridge this gap, we normalize capabilities against a reference baseline. Let $P_{ref}$ be the FP16 throughput of a standard node (e.g., Snapdragon 8 Gen 2). The normalized capability $C_{comp}^{(d)}$ for device $d$ is:
\begin{equation}
\label{eq:normalization}
C_{comp}^{(d)}(t) = \eta_{runtime} \cdot \frac{\text{FLOPS}_{d}(t)}{P_{ref}}
\end{equation}
where $\eta_{runtime} \in (0,1]$ reflects real-time thermal throttling. The memory capability $C_{mem}$ is calculated as the \textit{Effective Paged Capacity}, accounting for KV-Cache fragmentation.

\subsubsection{Dual-Mode Sensing}
The system employs a hybrid sensing strategy to track capabilities:

Active Probing (Setup Phase): During initialization, EdgeVisor executes lightweight micro-kernels to calibrate the baseline $\eta_{runtime}$ and network bandwidth.

Passive Piggybacking (Runtime): During inference, execution statistics are piggybacked onto gRPC signals. This allows the Virtualizer to continuously track the volatility vector $\Delta(t)$ with near-zero overhead.

\subsection{The VG Lifecycle Protocol}
\label{subsec: vg_lifecycle}

To guarantee robustness, the VG is governed by a rigorous lifecycle protocol modeled as a Finite State Machine (FSM).

\begin{figure}[t]
  \centering
  \includegraphics[width=0.9\columnwidth]{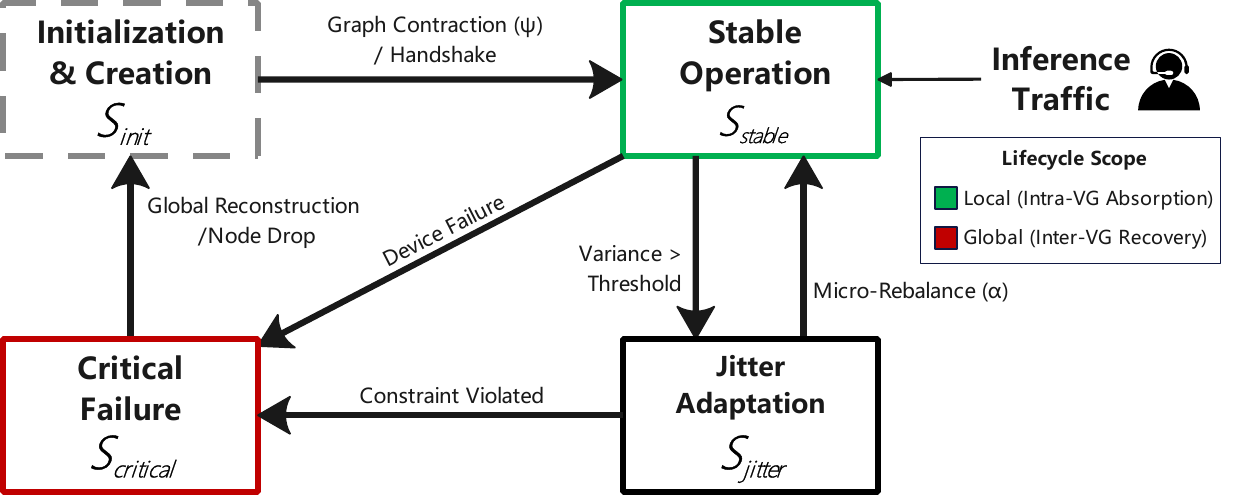}
  \caption{The Finite State Machine (FSM) governing the Virtual Group (VG) lifecycle. A hierarchical triggering mechanism locally absorbs transient jitters $(S_{jitter})$ and only escalates to global reconstruction $(S_{critical})$ upon strict constraint violations.}
  \label{fig:fsm}
  \vspace{-3mm}
\end{figure}

As shown in Fig. ~\ref{fig:fsm}, a VG transitions between four states:

\begin{enumerate}
    \item Initialization ($\mathcal{S}_{init}$): The Resource Virtualizer performs initial handshakes and resource negotiations. Devices with high network affinity are bonded into a new VG instance.

    \item Stable ($\mathcal{S}_{stable}$): The VG operates normally. Minor fluctuations are absorbed transparently. This is the dominant state where the Logical Loop operates efficiently.

    \item Jitter ($\mathcal{S}_{jitter}$): Triggered when internal variance exceeds a predefined tolerance threshold, yet Eq. (~\ref{eq:stability_condition}) still holds. The VG initiates Intra-VG Rebalancing to mitigate stragglers locally without alerting the global scheduler.

    \item Critical ($\mathcal{S}_{critical}$): Triggered by severe device dropout or persistent throttling. The VG declares itself Degraded, forcing the Orchestration Kernel to execute a global graph contraction to reconstruct the topology.
\end{enumerate}

To drive these FSM transitions, EdgeVisor maintains a lightweight adaptive heartbeat. The polling interval adapts dynamically to Round-Trip Time (RTT) variance, ensuring rapid failure detection without saturating the wireless network.

\section{The JIT Orchestration Kernel}
\label{sec: algorithm}

The heart of EdgeVisor is the \textbf{JIT Orchestration Kernel} (or simply \textbf{the Kernel}), a real-time scheduler responsible for mapping the logical LLM pipeline onto the virtualized resource fabric. Unlike static solvers that run once offline, the Kernel operates as a dynamic decision engine. It continuously monitors the telemetry feed from the virtualization plane and dynamically recompiles the execution plan $\mathcal{S}^* = \{\Psi, \mathbf{N}, \boldsymbol{\alpha}\}$ only when structural drifts are detected.

To achieve millisecond-level scheduling latency, the Kernel employs a Sequential Orthogonal Decomposition strategy to transform the global MINLP optimization into a pipelined decision process.

\subsection{Problem Formulation}
\label{subsec: problem formulation}

Under the \textbf{fundamental} Zero-Prior constraint, the system possesses only a static snapshot of the physical graph $\mathcal{G}_{phy}(t=0)$ obtained during initialization, while the actual runtime graph $\mathcal{G}_{phy}(t>0)$ is subjected to unprofiled, stochastic degradation. Operating within this blind domain, we formulate the dynamic scheduling problem as a Mixed-Integer Non-Linear Programming (MINLP) task. Given the logical requirement vector $V_{req}$ derived from model layers, our goal is to find the optimal global state sequence $\mathcal{S}_t = \{\Psi_t, \mathbf{N}_t, \boldsymbol{\alpha}_t\}$ over time $t$. This sequence represents the continuous mutation governed by the \textbf{Topology Planner} ($\Psi$), the \textbf{Pipeline Balancer} ($\mathbf{N}$), and the \textbf{Sharding Controller} ($\boldsymbol{\alpha}$).

We define the objective function $\mathcal{J}_{total}$ to minimize the total cost over a dynamic time window $\mathcal{T}$, balancing steady-state latency ($T_{inf}$) and transient adaptation cost ($C_{adapt}$):

\begin{equation}
\label{eq:global_objective}
\resizebox{0.48\textwidth}{!}{
$\min_{\{\mathcal{S}_t\}} \mathcal{J}_{total} = \int_{t \in \mathcal{T}} \left( T_{inf}(\mathcal{S}_t) + \lambda \cdot \mathbb{I}(\text{Trigger}_t) \cdot C_{adapt}(\mathcal{S}_{t-1} \to \mathcal{S}_t) \right) dt$
}
\end{equation}

$T_{inf}$ is modeled based on the pipeline bottleneck, and $C_{adapt}$ defines the penalty of state migration (primarily KV-Cache transfer). The optimization is subject to the following physical and logical constraints:

\begin{align}
\textbf{C1:} & \quad \sum_{l \in \text{Layers}(v_k)} R_{mem}(l) \le V_{cap}^{(k)}.mem \quad (\text{Memory Wall}) \\
\textbf{C2:} & \quad \min_{i,j \in v_k} w_{ij} \ge \theta_{conn} \quad (\text{Strong Connectivity}) \\
\textbf{C3:} & \quad \text{Order}(v_k) \prec \text{Order}(v_{k+1}) \quad (\text{Autoregressive Order})
\end{align}

\textbf{Challenge:} Directly solving this MINLP is NP-Hard due to the tight coupling of discrete graph partitioning ($\Psi$), integer task allocation ($\mathbf{N}$), and continuous weight tuning ($\boldsymbol{\alpha}$).

\subsection{Sequential Orthogonal Decomposition}
\label{subsec: decomposition strategy}

To ensure millisecond-level decision making, EdgeVisor employs a Sequential Orthogonal Decomposition strategy. We decouple the global problem into three sequentially dependent stages handled by the \textbf{Topology Planner}, the \textbf{Pipeline Balancer}, and the \textbf{Sharding Controller}:
\begin{equation}
    \begin{aligned}
    \Psi^* &= \arg\min_{\Psi} \mathcal{J}_{task} \\
    \mathbf{N}^* &= \arg\min_{\mathbf{N}|\Psi^*} \mathcal{J}_{token} \\
    \boldsymbol{\alpha}^* &= \arg\min_{\boldsymbol{\alpha}|\mathbf{N}^*} \mathcal{J}_{layer}
    \end{aligned}
\end{equation}

By fixing higher-level variables to constrain lower-level search spaces, we transform the monolithic NP-Hard problem into a cascading polynomial-time solution process. This decomposition is theoretically grounded in the orthogonality between the macro-pipeline structure and micro-tensor execution.

\subsection{The Hierarchical Solver}
\label{subsec: hierarchical vgp strategy}

To solve the sub-problems defined in Eq. \eqref{eq:global_objective}, the \textbf{JIT Orchestration Kernel} executes a hierarchical solving process as consolidated in Algorithm~\ref{alg:hierarchical_solver}.

\begin{algorithm}[t]
\caption{Hierarchical JIT Solver}
\label{alg:hierarchical_solver}
\SetAlgoLined
\KwIn{Physical Graph $\mathcal{G}_{phy} = (\mathcal{D}, \mathcal{E})$, Model Layers $L$, Max VGs $K$}
\KwOut{Optimal Configuration $\mathcal{S}^* = \{\Psi, \mathbf{N}, \boldsymbol{\alpha}\}$}

\tcp{Stage 1: Topology Planner}
$\mathcal{E}_{sorted} \leftarrow \text{SortLinksByBandwidthDesc}(\mathcal{E})$\;
$\Psi \leftarrow \text{InitVGs}(\mathcal{D})$\;
\While{$|\Psi| > K$ \textbf{and} $\mathcal{E}_{sorted}$ is not empty}{
    $(u, v) \leftarrow \mathcal{E}_{sorted}.\text{pop}()$\;
    \If{$\text{CanMerge}(u, v)$ based on C1 and C2}{
        $\Psi \leftarrow \text{MergeVGs}(\Psi, u, v)$\;
    }
}
Construct logical topology $\mathcal{G}_{active}$ based on $\Psi$\;

\tcp{Stage 2: Pipeline Balancer}
Initialize DP table $T[K][L] \leftarrow \infty$\;
\For{$k = 1$ \KwTo $K$}{
    \For{$l = 1$ \KwTo $L$}{
        Solve $T[k][l]$ using Eq. \eqref{eq:dp of token-granularity}\;
    }
}
$\mathbf{N}^* \leftarrow \text{Backtrack}(T[K][L])$\;

\tcp{Stage 3: Sharding Controller}
\ForEach{$v_k \in \Psi$}{
    Calculate total FLOPs $W_{total}$ for assigned layers $\mathbf{N}_k^*$\;
    $\boldsymbol{\alpha}_k^* \leftarrow \text{WaterFilling}(\mathbf{E})$ according to Eq. \eqref{eq:water_filling}\;
}
\Return{$\mathcal{S}^* \leftarrow \{\Psi, \mathbf{N}^*, \boldsymbol{\alpha}^*\}$}
\end{algorithm}

\subsubsection{Stage 1: The Topology Planner}
The \textbf{Topology Planner} runs in the background to analyze the bandwidth matrix provided by the virtualization plane. Since exact graph partitioning is NP-complete, it executes a greedy bandwidth-aware graph contraction routine. For example, in a physical subgraph with nodes $\{A, B, C\}$ and links $BW_{AB}=100, BW_{BC}=20$, the planner identifies $(A,B)$ as a high-affinity link. By checking resource constraints, it fuses them into a single logical node: VGs = $\{ \{A,B\}, \{C\} \}$. This encapsulates the high-bandwidth link $(A,B)$ inside the VG to support intensive Tensor Parallelism (TP), while the weaker link $(B,C)$ defines the pipeline parallelism boundary.

\subsubsection{Stage 2: The Pipeline Balancer}
Once VGs are established, the \textbf{Pipeline Balancer} utilizes dynamic programming to slice sequential LLM layers ($\mathbf{N}$) across the VGs. Unlike traditional feed-forward networks where pipeline stages can overlap processing for multiple micro-batches, the decode phase of an LLM is fundamentally autoregressive. For edge inference with a batch size of 1, the generation of Token $t+1$ strongly depends on the final projection of Token $t$. Consequently, execution across VGs is temporally sequential, and the end-to-end time-between-tokens (TBT) latency is the sum of all stage latencies. To optimize the end-to-end latency ($T_{inf}$), we define the state transition equation as:

\begin{equation}
\label{eq:dp of token-granularity}
    DP[k][l] = \min_{0 \le j < l} \left\{ DP[k-1][j] + T_{comp}^{(k)}(l-j) + \frac{D_{hidden}}{BW_{k-1,k}} \right\}
\end{equation}

where $DP[k][l]$ represents the minimum accumulated latency to process the first $l$ layers using the first $k$ VGs. $T_{comp}^{(k)}(l-j)$ represents the compute latency of the assigned layer block, and $\frac{D_{hidden}}{BW_{k-1,k}}$ denotes the network delay of transferring the hidden state across the physical boundary between $VG_{k-1}$ and $VG_k$.

\subsubsection{Stage 3: The Sharding Controller}
The finest control level is governed by the \textbf{Sharding Controller}, with calculations offloaded to the VG root to minimize global overhead. To bypass static profiling inaccuracies, the root tracks the observed execution time $t_j^{(obs)}$ for each device $j$, encapsulating both local computation and intra-VG communication delays. We define the effective processing rate as $E_j = \alpha_j^{(old)} / t_j^{(obs)}$. The \textbf{Sharding Controller} then executes a water-filling algorithm to determine the tensor split ratios ($\boldsymbol{\alpha}$) that minimize the straggler effect.

\textbf{Theorem 1 (Optimality of Water-Filling).} \textit{The optimal split ratio $\boldsymbol{\alpha}^*$ minimizing the maximum latency within a VG is achieved when the effective execution time of all devices is equalized.}

\textit{Proof Sketch.} Let the expected latency of device $j$ be $t_j(\alpha_j) = \alpha_j/E_j$. The objective function $f(\boldsymbol{\alpha}) = \max_j t_j$ is convex. Constructing the Lagrangian $\mathcal{L}(\boldsymbol{\alpha}, \lambda) = \max_j t_j + \lambda(\sum \alpha_j - 1)$ and applying KKT conditions, the gradient is zero only when all $t_j$ are identical. Thus, the closed-form solution is fundamentally proportional to $E_j$:

\begin{equation}
\label{eq:water_filling}
    \alpha_{k,j}^* = \frac{E_j}{\sum_{d \in v_k} E_d} 
\end{equation}

This $\mathcal{O}(|v_k|)$ analytical solution effectively absorbs both computation throttling and network jitter into a single observable metric, enabling millisecond-level adaptation.

The current JIT orchestration relies on the global root for macro-level monitoring. To address the potential single point of failure (SPOF) in the control plane under severe network partitioning, production deployments can adopt standard consensus protocols (e.g., Raft) among VG roots to elect a backup global root. The primary scope of this work, however, remains fundamentally focused on the data plane: resolving the optimization deadlock through KV-Cache state escape and zero-downtime recovery.

\subsection{State Evolution for Runtime Fabric}
\label{subsec: runtime evolution}

While the \textbf{JIT Orchestration Kernel} generates the optimal plan, the stateful runtime fabric executes it using an incremental state evolution mechanism to minimize the adaptation cost $C_{adapt}$.

\subsubsection{Adaptive Hierarchical Triggering Mechanism}
To drive the FSM transitions defined in Section~\ref{sec: system design}, the adaptive hierarchical triggering mechanism operates as a stability watchdog loop. First, it introduces variance-aware sensitivity by defining a dynamic threshold $\theta_{th} = SRTT_t + 3 \cdot RTTVar_t$. Second, it employs hierarchical hysteresis using an escalation counter to implement a filter-localize-escalate logic. This approach prioritizes low-cost adjustments via the \textbf{Sharding Controller} or \textbf{Pipeline Balancer}, and only escalates to global reconfiguration via the \textbf{Topology Planner} when local optimization fails to meet QoS targets.

\subsubsection{Differential State Transfer}
To minimize $C_{adapt}$, we replace the traditional stop-and-copy migration with a differential state transfer protocol. Rather than migrating the entire cache, EdgeVisor isolates the exact state delta by calculating the relative complement (set difference) of the allocation sets. For any device $d_j$, the state data required to be transferred over the network is fundamentally limited to the newly assigned workload:
\begin{equation}
    \Delta \mathbf{H} = \text{Context}(d_j)|_{\mathcal{S}_{new}} \setminus \text{Context}(d_j)|_{\mathcal{S}_{old}}
\end{equation}

Crucially, the overlapping data is never moved over the network. Instead, the memory manager simply updates the logical-to-physical address mapping table via pointer re-indexing. This mechanism provides the mathematical guarantee for a zero-downtime adaptation experience.

\subsection{Theoretical Complexity Analysis}
\label{subsec: complexity analysis}

To guarantee millisecond-level responsiveness, EdgeVisor reduces the NP-Hard scheduling problem to polynomial time through orthogonal decomposition (Table~\ref{tab:complexity}).

\begin{table}[htbp]
\centering
\caption{Computational Complexity Comparison}
\label{tab:complexity}
\footnotesize
\begin{tabular}{@{}lcc@{}}
\toprule
\textbf{Strategy} & \textbf{Complexity Class} & \textbf{Time Complexity} \\
\midrule
Global Brute Force & Exponential & $\mathcal{O}(K^{|\mathcal{D}|} \cdot L^K)$ \\
Traditional Greedy & Polynomial & $\mathcal{O}(L \cdot |\mathcal{D}|)$ \\
\textbf{EdgeVisor (Hierarchical)} & \textbf{Polynomial} & $\mathbf{\mathcal{O}(|\mathcal{D}|^3 + K \cdot L^2)}$ \\
\bottomrule
\end{tabular}
\end{table}

\textbf{Hierarchical Optimization.} The overall scheduling complexity is fundamentally bounded across three stages. (1) At the \textbf{Topology Planner} stage, the heuristic operates in $\mathcal{O}(|\mathcal{D}|^3)$. This is decoupled from the fast inference loop and triggered only by low-frequency structural events. (2) At the \textbf{Pipeline Balancer} stage, the 1D dynamic programming runs in $\mathcal{O}(K \cdot L^2)$. (3) At the \textbf{Sharding Controller} stage, the optimization yields a closed-form solution with linear complexity $\mathcal{O}(|v_k|)$.

\textbf{Convergence and Stability.} The adaptive hierarchical triggering mechanism utilizes structural hysteresis to ensure stability. Because the triggering threshold $\theta_{th}$ expands proportionally with the network variance $RTTVar$, the system naturally freezes its configuration during chaotic, high-frequency jitter periods, fundamentally avoiding divergent behavior.
\section{Stateful Runtime Fabric and Implementation}
\label{sec: implementation}

We implemented EdgeVisor as a standalone, cross-platform C++ runtime library ($\approx$ 15,000 LoC) based on the Dllama framework. Unlike conventional inference engines that statically map weights to hardware, EdgeVisor operates as a distributed execution fabric located between the host OS and the LLM application layer. It translates dynamic schedules from the JIT planner into device-level hardware commands without stalling the pipeline. The runtime consists of three core subsystems: a decoupled runtime engine that breaks the model into granular operators (Section ~\ref{subsec: runtime_engine}), an indirection-based execution fabric utilizing pointer swizzling tables for $\mathcal{O}(1)$ topology mutation (Section ~\ref{subsec: pointer_tables}), and a zero-recomputation KV-Cache manager that maintains a Shadow KV-Cache to bypass network migrations (Section ~\ref{subsec: shadow_kv_cache}).

\subsection{The EdgeVisor Runtime Engine}
\label{subsec: runtime_engine}
To support JIT orchestration, the runtime engine decouples model execution through operator injection and hardware abstraction. First, we decompose the LLM forward pass into atomic operators (e.g., matrix multiplication) and inject custom distributed operators (\texttt{SendTensor}, \texttt{RecvTensor}, \texttt{DynamicWait}) directly into the execution DAG, converting the static model into an event-driven distributed pipeline. Concurrently, the runtime profiles device capabilities (memory, FLOPS, bandwidth) into a hardware abstraction layer (HAL) and parses the LLM architecture to extract computational boundaries. Correlating these metrics allows the JIT Orchestration Kernel to estimate latencies and initialize the topology.

\subsection{Indirection-Based Execution Fabric}
\label{subsec: pointer_tables}
To mutate the logical pipeline in milliseconds, EdgeVisor introduces an indirection layer utilizing operator and weights pointer swizzling tables. The task sequence generated by the orchestration kernel is stored in an operator index table mapping to physical memory addresses. During reconfiguration, EdgeVisor updates these pointer mappings rather than tearing down the pipeline, successfully reducing global adaptation to an $\mathcal{O}(1)$ memory operation. Furthermore, to avoid OOM crashes, EdgeVisor maintains a weights pointer table. Devices load only the physical weight blocks strictly required for their assigned workload subset (e.g., specific attention heads or an \texttt{RMS\_Norm} tensor), ensuring efficient memory utilization.

\subsection{Zero-Recomputation KV-Cache Manager}
\label{subsec: shadow_kv_cache}
Transferring gigabytes of KV-Cache over volatile wireless links causes migration storms, and dropping it forces recomputation. EdgeVisor resolves this trade-off using an active redundancy mechanism where devices maintain a Shadow KV-Cache. Within a VG, devices maintain the KV-Cache for a wider range of attention heads than they actively compute during the forward pass. For instance, a device computing heads $[4, 5, 6, 7]$ may concurrently maintain the KV-Cache for $[3, 4, 5, 6, 7, 8]$, where heads $3$ and $8$ act as the Shadow cache.

This architecture introduces a deliberate systems trade-off. Calculating the KV-Cache for a single head consumes approximately $15\%$ of the compute required for its full forward pass, accompanied by an $\approx 20\%$ increase in memory footprint. To prevent this spatial redundancy from triggering out-of-memory faults or OS-level paging on constrained devices, EdgeVisor strictly isolates Shadow KV-Cache within pre-allocated memory pools. Consequently, the architectural cost manifests as a deterministic reduction in the maximum supported context length or concurrent batch size limit. For typical interactive edge AI workloads operating at a batch size of 1, this spatial trade-off effectively guarantees continuous execution without violating physical memory walls.

Ultimately, this redundancy enables zero-downtime rebalancing. When the JIT planner triggers intra-VG rebalancing (Eq. ~\ref{eq:stability_condition}), it updates the operator pointer table to activate the shadow heads on healthy devices. Since the context is pre-computed locally, the workload shifts without network state migration or token recomputation.

\section{Evaluation}
\label{sec: experiments}

To evaluate EdgeVisor under the dual Zero-Prior dynamics of edge-native environments, we deploy a prototype on a heterogeneous hardware cluster. The evaluation focuses on four objectives: (1) Quantifying steady-state throughput relative to the Shadow KV-Cache overhead; (2) Assessing system behavior and recovery latency during network and compute fluctuations; (3) Comparing convergence time and recovery stability against dynamic baselines; and (4) Measuring the spatial and computational overhead introduced by the redundant state architecture.

\begin{figure}[t]
  \centering
  \includegraphics[width=0.9\columnwidth]{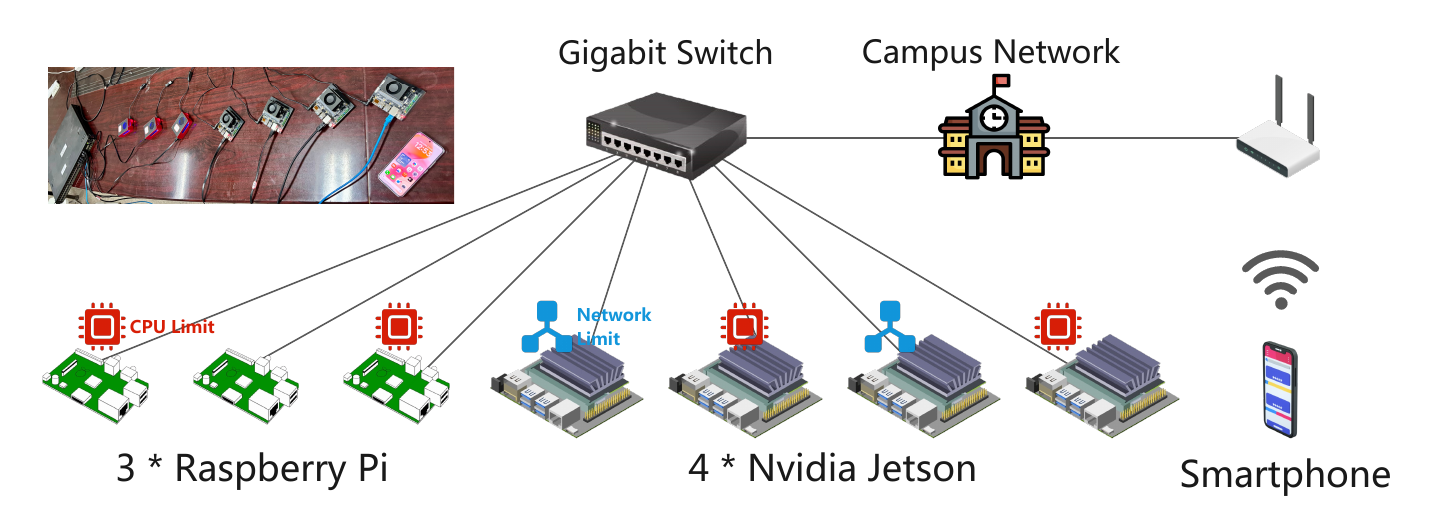}
  \caption{The experimental topology built by EdgeVisor consists of multiple Raspberry Pis and Jetsons directly connected via a Gigabit switch, along with an MI 13 connected via WiFi.}
  \label{fig:experiment environment}
\end{figure}

\textbf{Hardware testbed \& Physical topology.} As summarized in Table~\ref{tab:hardware}, we construct a heterogeneous 8-node edge cluster categorized into three operational profiles: Heavy-Edge (Jetson), Light-Edge (Raspberry Pi), and Mobile-Edge (Xiaomi 13). As shown in Figure ~\ref{fig:experiment environment}, Jetson and Raspberry Pi units connect to a Gigabit switch, while the smartphone connects to a Wi-Fi 6 router on 2.4 GHz; both the switch and the router are uplinked to the campus network.

\begin{table}[htb]
\caption{Hardware Testbed and Network Configuration}
\label{tab:hardware}
\centering
\footnotesize
\begin{tabular}{lcccc}
\toprule
\textbf{Device Profile} & \textbf{Count} & \textbf{RAM} & \textbf{Compute} & \textbf{Network} \\
\midrule
Heavy-Edge (Orin NX) & 2 & 16GB & 60 GFLOPS & Gigabit \\
Heavy-Edge (Orin Nano) & 2 & 8GB & 50 GFLOPS & Gigabit \\
Light-Edge (RPi 4B) & 3 & 2GB & 13.5 GFLOPS & Gigabit \\
Mobile-Edge (Xiaomi 13) & 1 & 12GB & 90 GFLOPS & Wi-Fi 6 \\
\bottomrule
\end{tabular}
\end{table}

\textbf{Workloads.} The evaluation utilizes the ShareGPT dataset. The inference workload is configured with a context length (prefill) of 8192 tokens and a generation length (decode) of 128 tokens. The batch size is strictly set to 1, representing typical interactive edge AI scenarios. 

\textbf{Baseline configurations.} EdgeVisor is benchmarked against four state-of-the-art frameworks: Prima.cpp, EXO, Dllama, and LinguaLinked. To ensure strict evaluation fairness, all baselines and EdgeVisor utilize the Llama.cpp backend and are uniformly aligned using INT4 quantization.

\textbf{Volatility injection.} To inject stochastic wireless volatility systematically, the wired nodes are managed by the Linux Traffic Control (\texttt{tc}) utility. The steady-state network matrix is calibrated to baseline conditions: Raspberry Pis (10 MBps, 10 ms latency), Xiaomi 13 ($\approx$8 MBps, $\approx$23 ms latency), and Jetsons (7 to 8 MBps, 10 to 14 ms latency). Fluctuations are introduced via \texttt{tc} for network limits and \texttt{cpulimit} for computational constraints at predetermined timestamps.

\textbf{Enforcing Zero-Prior knowledge boundaries.} To validate operations under Zero-Prior conditions, architectural visibility boundaries are enforced. The global orchestrator establishes the VG during initialization. Once inference begins, telemetry data is structurally isolated: the Global Root observes macro-level Stage execution times and remains unaware of specific physical node metrics, while Local VG Roots monitor intra-group device latencies without visibility into the global pipeline status.

\subsection{Steady-State Performance}

\begin{figure}[htb]
    \centering
    \includegraphics[width=0.7\linewidth]{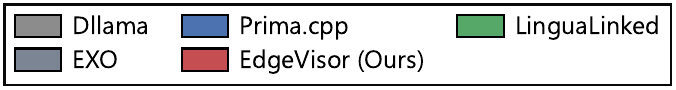} 
    
    \vspace{3pt} 
    
    \begin{subfigure}[b]{0.48\linewidth}
        \centering
        \includegraphics[width=\linewidth]{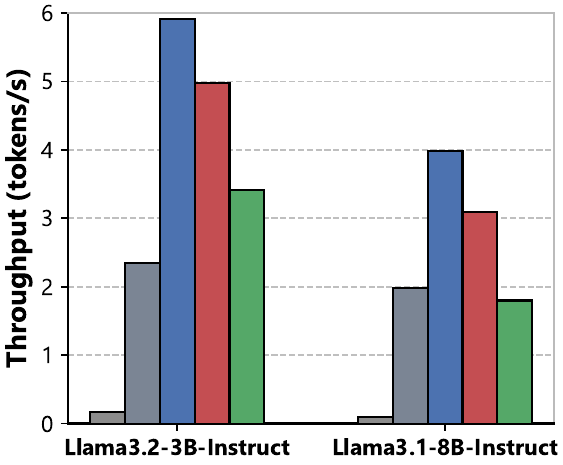}
        \caption{Throughput Evaluation}
        \label{fig:steady_throughput} 
    \end{subfigure}
    \hfill
    \begin{subfigure}[b]{0.48\linewidth}
        \centering
        \includegraphics[width=\linewidth]{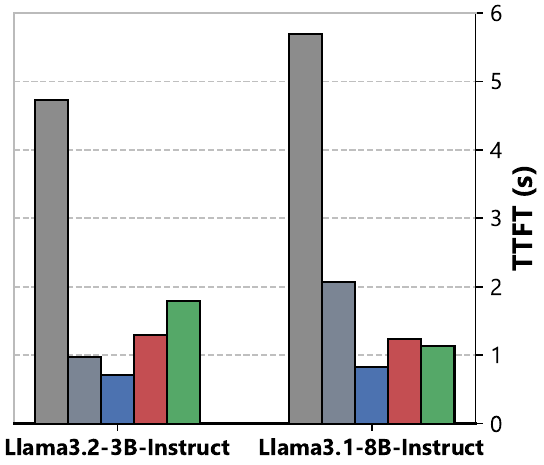}
        \caption{Time to First Token}
        \label{fig:steady_ttft} 
    \end{subfigure}
    
    \caption{Steady-state performance under Zero-Prior conditions. Despite carrying Shadow KV-Cache redundancy, EdgeVisor maintains competitive throughput and TTFT, significantly outperforming dynamic baselines by reducing pipeline execution bubbles.}
    \label{fig:e2e_steady_combined}
    \vspace{-3mm}
\end{figure}

We establish the baseline throughput of EdgeVisor against static frameworks (Prima.cpp, EXO, Dllama) and dynamic frameworks (LinguaLinked) on Llama-3.2-3B and Llama-3.1-8B models before introducing volatility.

As shown in Figure~\ref{fig:e2e_steady_combined}, Prima.cpp exhibits the highest static throughput and lowest Time-To-First-Token (TTFT). Prima.cpp employs a zero-redundancy static allocation strategy, matching workloads to the initial hardware profile without reserving computing resources for potential adaptation. 

EdgeVisor ranks second in steady-state throughput. This position reflects its operational overhead: EdgeVisor intentionally reserves local computation capacity to maintain the Shadow KV-Cache within each VG. EdgeVisor outperforms the dynamic baseline, LinguaLinked. The performance differential stems from parallelism architectures. LinguaLinked utilizes pure Pipeline Parallelism (PP). When the batch size is 1, pure PP introduces sequential execution bubbles; nodes must idle while waiting for preceding pipeline stages to complete. EdgeVisor mitigates this through its VG abstraction, establishing Tensor Parallelism (TP) combined with PP, reducing execution bubbles and maintaining $O(1)$ routing complexity during stable conditions.

Regarding TTFT, EdgeVisor records a marginal increase compared to static baselines. This delay is attributed to the required system initialization protocol. During startup, EdgeVisor executes the pre-allocation of Shadow KV-Cache pointer swizzling tables and computes the initial state for the assigned redundant attention heads. This initialization overhead is a prerequisite for enabling subsequent zero-downtime adaptation during the decode phase.

\subsection{Breaking the Optimization Deadlock}

\begin{figure}[htb]
  \begin{subfigure}{\linewidth}
    \centering
    \includegraphics[width=0.9\linewidth]{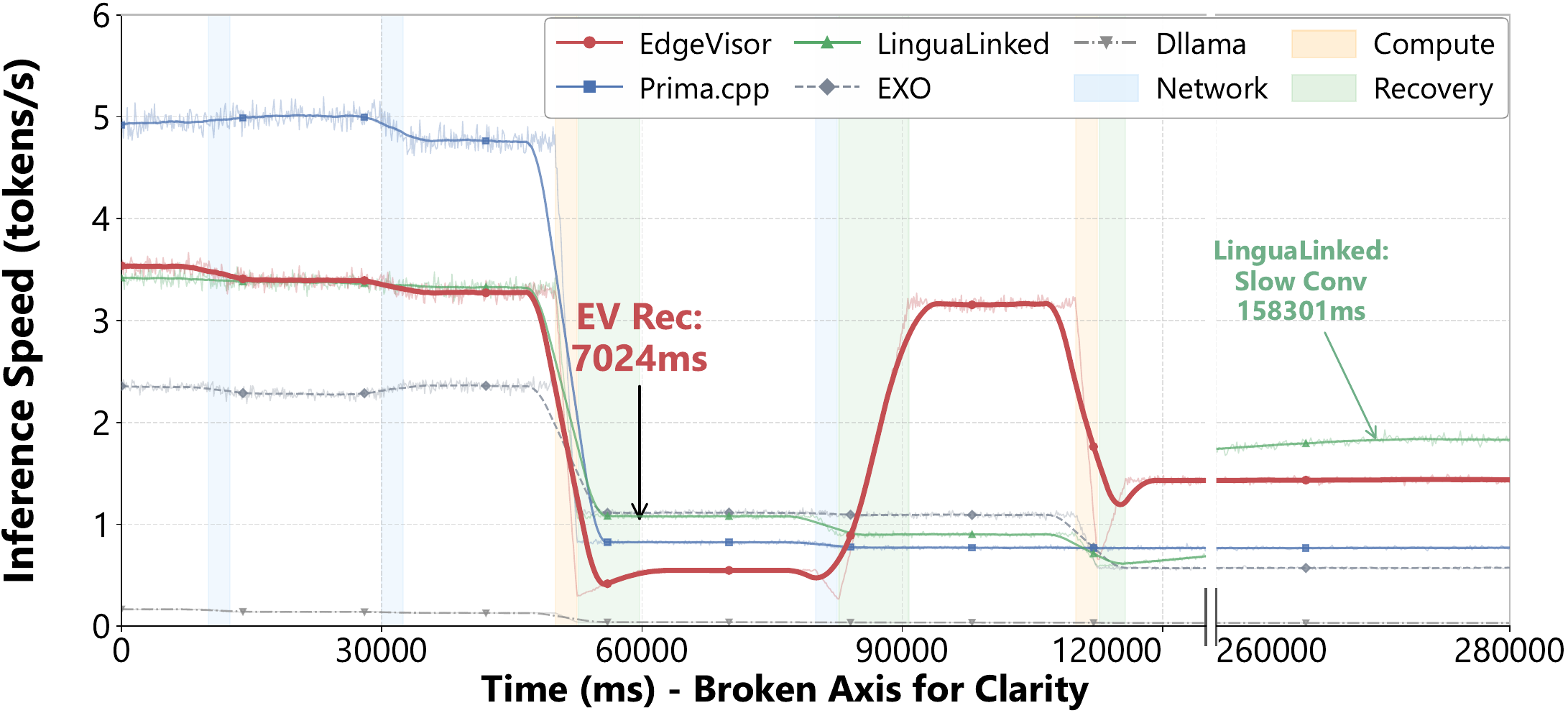}
    \caption{End-to-End Throughput Stability (Llama-3B)}
    \label{fig:dynamic_3b}
  \end{subfigure}

  \vspace{8pt} 

  \begin{subfigure}{\linewidth}
    \centering
    \includegraphics[width=0.9\linewidth]{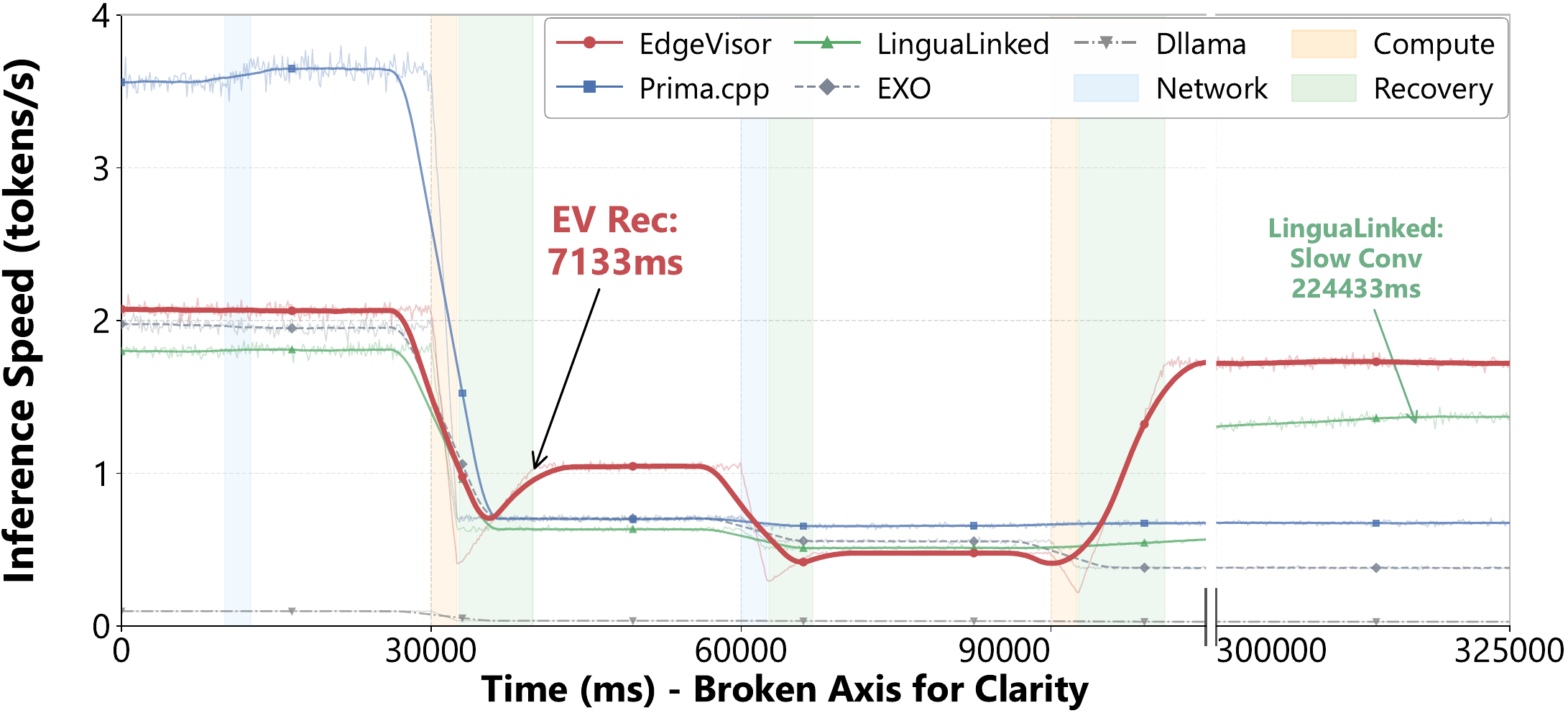}
    \caption{End-to-End Throughput Stability (Llama-8B)}
    \label{fig:dynamic_8b}
  \end{subfigure}

  \caption{End-to-end throughput stability under injected physical volatility. Unlike baselines paralyzed by state migration storms, EdgeVisor utilizes pointer swizzling to bypass network bottlenecks, maintaining deterministic resilience across both Llama-3B and 8B models.}
  \label{fig:e2e_dynamic_combined}
  \vspace{-2mm}
\end{figure}

We introduce physical volatility into the cluster at specific timestamps. For the 3B model, anomalies are injected at 10s, 30s, 50s, 80s, and 110s. For the 8B model, anomalies are injected at 10s, 30s, 60s, and 90s. 

Figure~\ref{fig:e2e_dynamic_combined} illustrates the system responses to these fluctuations. Static frameworks experience sustained throughput degradation. Prima.cpp shows the most significant performance drop, as its zero-redundancy configuration lacks alternative execution paths when the primary allocated nodes are throttled.

LinguaLinked attempts dynamic recovery but encounters an optimization deadlock. In the 8B model evaluation, LinguaLinked exhibits a stalling period of 224,433 ms (approximately 3.7 minutes) after the anomaly injection. In the 3B model, the stall duration is 158,301 ms. The scheduling algorithm of LinguaLinked evaluates the cost of KV-Cache migration and determines that it exceeds the immediate optimization benefit. Consequently, the JIT Orchestration Kernel defers the policy update until the current sequence generation completes, forcing the system to operate under degraded performance for the duration of the stall.

EdgeVisor demonstrates a deterministic recovery trajectory. The initial V-shaped dip in EdgeVisor's throughput constitutes a prescribed hysteresis window. System telemetry indicates that EdgeVisor requires $\approx$2000 ms to detect the performance degradation, followed by $\approx$4000 ms to execute the pointer swizzling operations and inject the new inference strategy. This combined 6000 to 7000 ms interval prevents topology oscillation under high-frequency transient jitter. Following this observation window, EdgeVisor restores execution, executing the differential state transfer to bypass the physical network migration of the KV-Cache entirely.

\subsection{Convergence Speed and Quality}

\begin{figure}[htb] 
    \begin{subfigure}[b]{\linewidth} 
        \centering
        \includegraphics[width=0.8\linewidth]{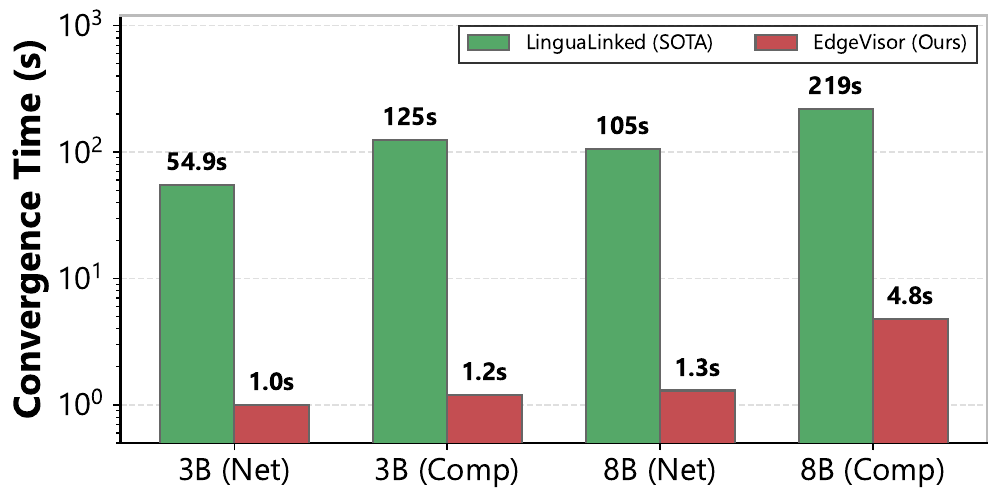}
        \caption{3B Model: Convergence Speed}
        \label{fig:convergence_speed} 
    \end{subfigure}
    
    \vspace{0pt} 
    
    \begin{subfigure}[b]{\linewidth} 
        \centering
        \includegraphics[width=0.8\linewidth]{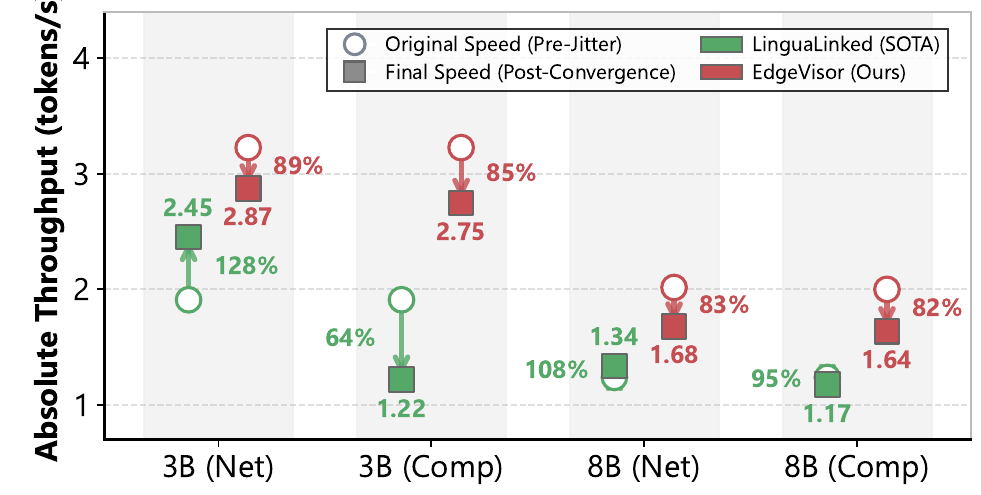}
        \caption{3B Model: Optimization Result}
        \label{fig:convergence_quality} 
    \end{subfigure}
    
    \caption{Micro-benchmark of adaptation efficiency. (a) EdgeVisor achieves up to 70x faster convergence by eliminating physical state transfers. (b) Convergence quality remains stable at 80\% to 90\%, closely approaching the theoretical upper bound of the degraded physical topology.}
    \label{fig:convergence_combined} 
\end{figure}

Figure~\ref{fig:convergence_combined} quantifies the dynamic adaptation performance of EdgeVisor and LinguaLinked.

Figure~\ref{fig:convergence_speed} shows that EdgeVisor reduces convergence time by up to 70$\times$. The convergence limitation of LinguaLinked is governed by physical network constraints. For the Llama-3.1-8B model with INT4 quantization and 8192 context tokens, migrating the KV-Cache for a single layer requires transferring approximately 8MB of data. If the JIT Orchestration Kernel determines that 6 layers must be migrated to a new node, the total data volume is 48MB. Under a throttled edge network bandwidth of 3 MBps, the physical transmission delay for one reallocation is $\approx$16 seconds. If multiple migrations are triggered, the accumulated delay reaches the 54.9s convergence time shown in Figure~\ref{fig:convergence_speed}.

Figure~\ref{fig:convergence_quality} details the final convergence quality. LinguaLinked exhibits a >100\% recovery rate under specific network drops (e.g., 128\% in the 3B model). This occurs because it abandons the degraded nodes entirely and consolidates the workload on stronger nodes, resulting in a higher final steady-state throughput. However, achieving this throughput requires the aforementioned 54.9 seconds of state migration downtime. In interactive LLM applications, minimizing the total makespan (Time-to-Completion) dictates that continuous generation is prioritized over marginal steady-state gains that incur multi-second stalling.

EdgeVisor stabilizes at an 80\% to 90\% recovery rate within $\approx$1.0s. The $\approx$85\% recovery metric reflects the lowered physical computational capacity of the throttled hardware cluster. EdgeVisor approaches the theoretical upper bound of the newly degraded physical topology, restoring the maximum available throughput without incurring cross-node state migration delays.

\subsection{Ablation Study for the Hierarchical JIT Mechanism}

\begin{figure}[htb]
    \centering
    \includegraphics[width=0.5\linewidth]{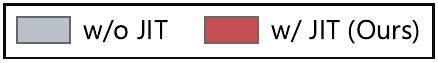} 
    
    \vspace{5pt} 
    
    \begin{subfigure}[b]{0.48\linewidth}
        \centering
        \includegraphics[width=\linewidth]{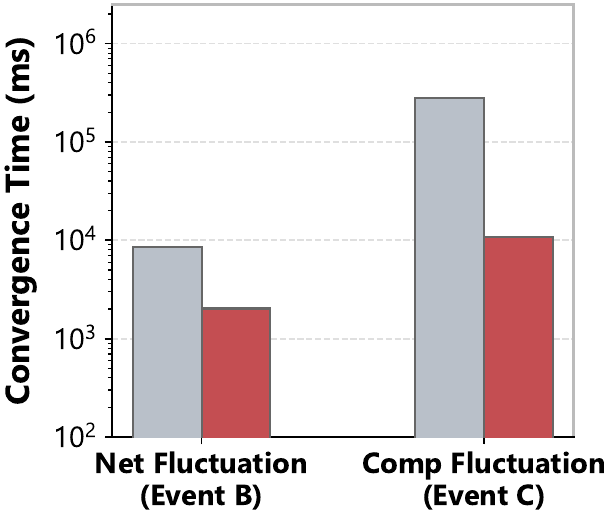}
        \caption{Ablation Study on Convergence Speed}
        \label{fig:ablation_convergence_speed} 
    \end{subfigure}
    \hfill
    \begin{subfigure}[b]{0.48\linewidth}
        \centering
        \includegraphics[width=\linewidth]{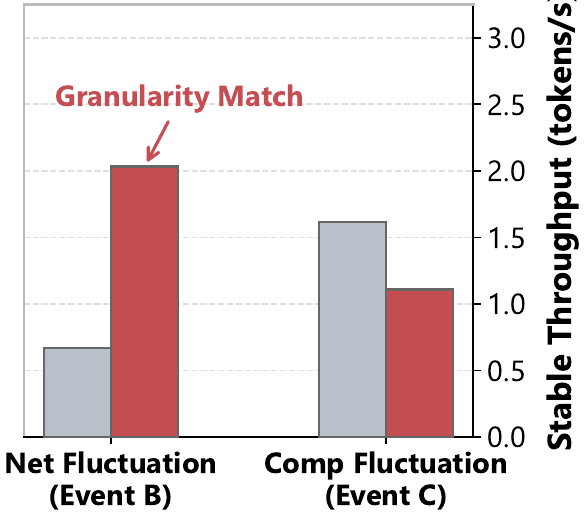}
        \caption{Ablation Study on Optimization Result}
        \label{fig:ablation_optimization_result} 
    \end{subfigure}
    
    \caption{Ablation study of the JIT Orchestration Kernel. The hierarchical design ensures granularity matching between physical anomalies and recovery actions, preventing systemic oscillation (Event B) and minimizing striding costs (Event C).}
    \label{fig:ablation_jit_performance}
\end{figure}

\begin{figure}[htb]
    \includegraphics[width=0.9\linewidth]{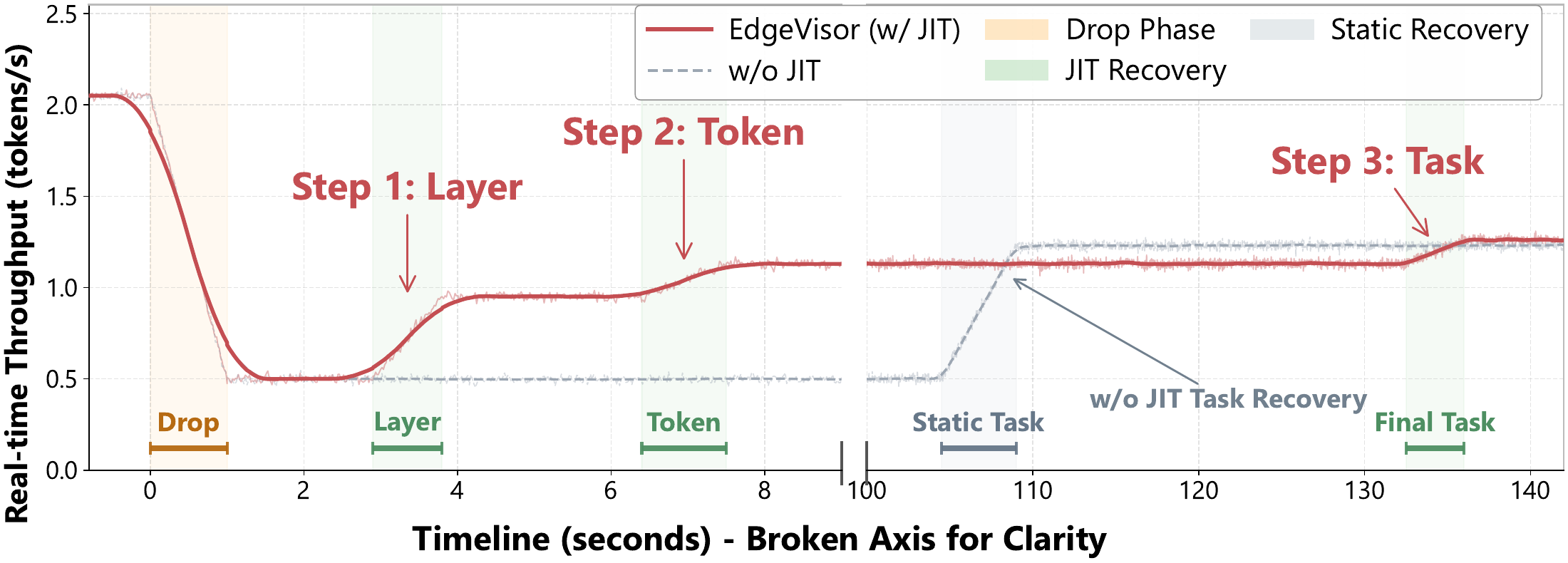}
    
    \caption{The Try-and-Upgrade escalation protocol (Layer $\rightarrow$ Token $\rightarrow$ Task) safely isolates bottlenecks at the lowest possible granularity, effectively averting prolonged pipeline degradation.}
    \label{fig:ablation_study_c}
\end{figure}

We ablate EdgeVisor's JIT Orchestration Kernel to validate the necessity of the Sharding Controller, Pipeline Balancer, and Topology Planner. Figure~\ref{fig:ablation_study_c} quantifies the performance impact of this hierarchical design under isolated anomaly events. The baseline \textit{w/o JIT} represents a dynamic system constrained to coarse-grained (Task-level) reallocation.

\textbf{Oscillation Prevention.} As shown in Figure~\ref{fig:ablation_jit_performance} for Event B (Network Fluctuation), the \textit{w/o JIT} baseline applies global Topology Planner reconfiguration to localized network jitter, resulting in a suboptimal recovery (0.6 tokens/s). The JIT architecture isolates this fluctuation by applying a local adjustment via the Sharding Controller, resolving the bottleneck without altering the global computational distribution.

\textbf{Cost vs. Recovery Trade-off.} As detailed in Figure~\ref{fig:ablation_jit_performance} for Event C (Compute Fluctuation), the \textit{w/o JIT} baseline triggers an expensive Topology Planner reconstruction. It achieves a higher final throughput (1.6 tokens/s) but requires 5 minutes ($3\times10^5$ ms) of system latency to converge. EdgeVisor's Pipeline Balancer adjustment yields a lower peak throughput (1.1 tokens/s) but restores execution in 10 seconds ($10^4$ ms). This result demonstrates the system design choice: prioritizing continuous availability over absolute peak throughput during severe hardware degradation to prevent application timeouts.

\textbf{Escalation Protocol.} Figure~\ref{fig:ablation_study_c} records EdgeVisor's escalation sequence. The system sequentially triggers the Sharding Controller, Pipeline Balancer, and ultimately the Topology Planner to match the severity of the bottleneck. This granular progression restricts adaptation overhead to the lowest applicable structural level.

\subsection{System Overhead Analysis}

\begin{figure}[htb]
    \centering
    \includegraphics[width=0.7\linewidth]{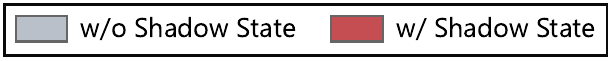} 
    
    \vspace{5pt} 
    
    \begin{subfigure}[b]{0.48\linewidth}
        \centering
        \includegraphics[width=\linewidth]{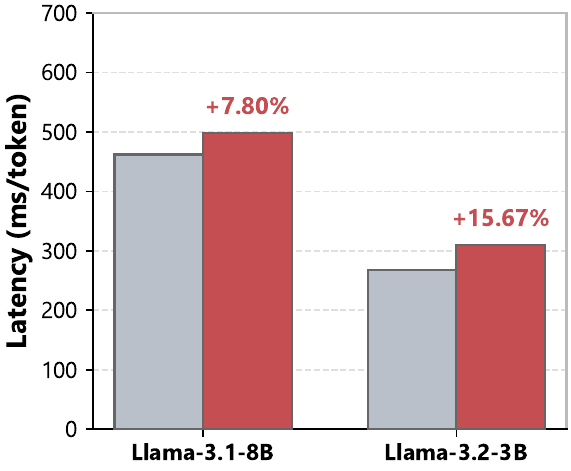}
        \caption{Computation Overhead}
        \label{fig:computation_overhead} 
    \end{subfigure}
    \hfill 
    \begin{subfigure}[b]{0.48\linewidth}
        \centering
        \includegraphics[width=\linewidth]{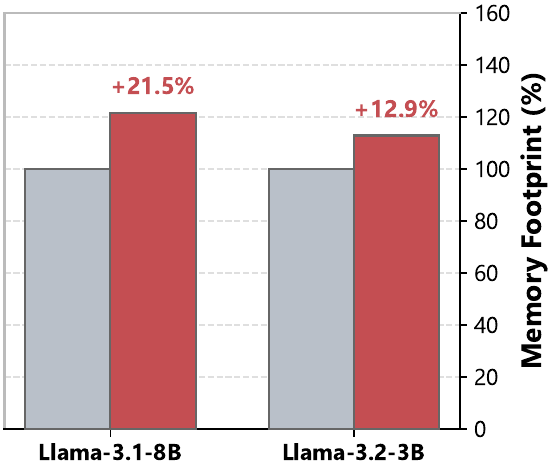}
        \caption{Memory Overhead}
        \label{fig:memory_overhead} 
    \end{subfigure}
    
    \caption{System overhead introduced by the Zero-Recomputation Shadow KV-Cache. Trading a modest $\approx$15\% compute and $\approx$20\% memory footprint during steady-state execution proactively eliminates gigabyte-level network state migrations, validating this architectural trade-off for guaranteeing zero-downtime adaptation in Zero-Prior environments.}
    \label{fig:overhead_cost_study}
    \vspace{-3mm}
\end{figure}

The Shadow KV-Cache architecture trades spatial footprint for temporal stability. Figure~\ref{fig:overhead_cost_study} quantifies this overhead.

Maintaining redundant KV-Caches and pre-loaded weights introduces a computation latency overhead of 7.8\% to 15.7\%, and a memory footprint increase of 12.9\% to 21.5\% across the 3B and 8B models. In resource-constrained edge environments, allocating an additional $\approx$20\% memory footprint is a required operational condition for EdgeVisor. 

When a physical anomaly is confirmed, EdgeVisor executes the recovery by directly modifying the start and end indices of the Attention Heads assigned to the respective devices, along with the corresponding KV-Cache index boundaries via the pointer swizzling tables. Because the Shadow KV-Cache is implicitly maintained in RAM, this operation executes with $O(1)$ complexity. It avoids recomputation and bypasses TCP transmission. The measured memory and computation overheads are the architectural cost required to enable this zero-downtime adaptation.
\section{Related Work}
\label{sec: related works}

The transition from cloud-centric execution to the edge-native paradigm fundamentally reshapes the landscape of LLM deployment. While early research validated the feasibility of running large models on constrained devices through distributed collaborative inference ~\cite{kafetzis2025large, macario2505model, deng2025federated}, the focus has now shifted to sustaining stability in volatile environments.

\textbf{Static and Heterogeneity-Aware Inference.} Pioneering works adapt pipeline and tensor parallelism from data centers to the edge. Early attempts like Distributed-Llama ~\cite{dllama} treated edge clusters with uniform partitioning, overlooking intrinsic hardware heterogeneity. State-of-the-art works like Exo ~\cite{exo2024} and Prima.cpp ~\cite{li2025prima} advance this by introducing heterogeneity-aware scheduling, utilizing offline profiling to generate non-uniform partitioning plans. However, these paradigms rely on the implicit assumption of temporal stationarity---that profiled performance remains constant. In edge-native scenarios, factors like thermal throttling introduce a highly time-variant dimension. This leads to the Optimization Deadlock: pre-calculated optimal strategies rapidly degrade as the physical environment drifts, yet the cost of global re-profiling is too high for online adaptation.

\textbf{Dynamic Offloading and Scheduling.} To address runtime drift, frameworks like CoDL ~\cite{jia2022codl} enable fluid task migration in traditional DNNs based on real-time network conditions. However, naively porting these algorithms to LLMs reveals a critical granularity mismatch. Traditional DNNs are functionally stateless, whereas autoregressive LLM inference is anchored by a substantial KV-Cache. Existing frameworks like LinguaLinked ~\cite{zhao2024lingualinked} lack a virtualization layer to manage this state, leading to severe physical-logical entanglement. They handle migration by destructively reconstructing the graph on new nodes. This creates a paradox: migrating tasks to avoid a straggler triggers a substantial migration storm, where the network latency penalty heavily negates the intended compute gain, confirming the absolute necessity of EdgeVisor's zero-recomputation KV-Cache manager.

\textbf{System Optimizations for LLM Inference.} Memory management techniques like vLLM ~\cite{kwon2023efficient} and quantization methods (e.g., GPTQ ~\cite{frantar2022gptq}, AWQ ~\cite{lin2024awq}) achieve breakthroughs in single-node efficiency by drastically reducing memory footprint and computational overhead. However, these contributions are fundamentally orthogonal to distributed orchestration. They focus strictly on maximizing intra-node efficiency but do not address inter-node coordination. According to Amdahl's Law, a cluster of highly optimized single nodes will still suffer from global stalling due to inter-node load imbalance or wireless network jitter. EdgeVisor naturally integrates these node-level engines into its execution fabric, but crucially adds the JIT orchestration kernel required to bridge them into a resilient distributed system.

\section{Discussion and Conclusion}
\label{sec: conclusion}

\textbf{Concluding Remarks.} This paper introduces EdgeVisor, a capability-centric distributed LLM runtime that breaks the optimization deadlock in edge-native environments. By decoupling logical execution from physical volatility via the VG abstraction and a 3-level JIT orchestrator, EdgeVisor absorbs unprofiled hardware and network jitters. Crucially, our Shadow KV-Cache and pointer swizzling mechanisms eliminate prohibitive network migration storms, achieving zero-downtime adaptation with competitive steady-state throughput.

\textbf{Limitations and Future Work.} EdgeVisor fundamentally trades spatial footprint ($\approx$15\% compute and $\approx$20\% memory redundancy) for temporal stability. While our CPU-bounded prototype establishes a controlled evaluation baseline, it highlights two critical dimensions for future research. First, continuous shadow computation on passively cooled devices may accelerate OS-level thermal throttling, inadvertently injecting new compute fluctuations. Future orchestrators require a temperature-aware feedback loop to dynamically modulate the Shadow KV-Cache size under strict thermal envelopes. Second, extending the stateful runtime fabric to execute and synchronize Shadow KV-Cache across the fragmented memory topologies of heterogeneous accelerators (e.g., mobile GPUs and NPUs) presents an orthogonal system challenge for future exploration.

\bibliographystyle{ACM-Reference-Format}
\bibliography{refs} 



\end{document}